\documentclass[10pt,sigconf,nonacm]{acmart}
\usepackage{algorithm}
\usepackage{algpseudocode}
\usepackage{subcaption}
\usepackage{stfloats}
\usepackage[normalem]{ulem}
\usepackage[utf8]{inputenc}
\usepackage{tcolorbox}
\usepackage{xcolor}
\usepackage{enumitem}
\usepackage{framed}
\usepackage{color}
\usepackage{cleveref}   

\definecolor{shadecolor}{gray}{0.90}

\AtBeginDocument{%
  }

\setcopyright{acmlicensed}
\copyrightyear{2026}
\acmYear{2026}
\acmDOI{XXXXXXX.XXXXXXX}
\acmConference[Conference acronym 'XX]{Make sure to enter the correct
  conference title from your rights confirmation email}{June 03--05,
  2018}{Woodstock, NY}
\acmISBN{978-1-4503-XXXX-X/2018/06}

\begin{document}

\title{Mind the MoQ Gap: From Protocol Promise to Application Readiness}



\author{Tawsif Shahriar}
\affiliation{%
  \institution{University of Virginia}
  \city{}
  \country{}}

\author{Siyuan Wu}
\affiliation{%
  \institution{University of Virginia}
  \city{}
  \country{}
}

\author{Oliver Michel}
\affiliation{%
 \institution{Princeton University}
 \city{}
 \state{}
 \country{}}

\author{Hyojoon Kim}
\affiliation{%
  \institution{University of Virginia}
  \city{}
  \state{}
  \country{}}

\renewcommand\footnotetextcopyrightpermission[1]{} 

\newcommand{\fp}{\vspace*{0.00in}\noindent}
\newcommand{\boldpara}[1]{\fp {\bf #1}}
\newcommand{\joon}[1]{{\color{cyan} [Joon: #1]}}
\newcommand{\oliver}[1]{{\color{olive} [Oliver: #1]}}
\newcommand{\tawsif}[1]{{\color{red} [Tawsif: #1]}}

\renewcommand{\shortauthors}{Tawsif et al.}

\begin{abstract}

Media over QUIC (MoQ) promises scalable, low-latency media delivery and is generating significant interest as a foundation for real-time communication. However, can it seamlessly support different types of applications, including video conferencing? We answer this question through a measurement study of a MoQ-based conferencing system. We find that bandwidth estimation based on QUIC congestion control can be inaccurate and lead to underutilization or unstable bitrate adaptation. We quantify this phenomenon across network conditions, identify when its impact diminishes, and explore mitigation strategies. Our results show that achieving sufficient throughput is not enough for interactive media: timing stability is equally critical. These findings expose a gap between MoQ's protocol-level capabilities and the requirements of real-time video conferencing.

\end{abstract}

\maketitle

\section{Introduction}
\label{sec:intro}

Media over QUIC (MoQ) is a publish/subscribe protocol~\cite{ietf-moq-transport-22} built on top of QUIC~\cite{rfc9000} to support the full spectrum of Internet media delivery, ranging from on-demand and live streaming to real-time interactive communication~\cite{curley:moq-use-cases, english:refactoring-internet-real-time-media-stack}. Despite the growing momentum and promises surrounding MoQ, there are limited studies evaluating its readiness for real-world media workloads and applications.

In this paper, we focus on video conferencing over MoQ. In particular, we ask whether MoQ is truly a \emph{one-size-fits-all system} and a drop-in replacement for real-time communication (RTC) stacks such as  WebRTC, as it is often suggested~\cite{curley:moq-use-cases, english:refactoring-internet-real-time-media-stack}.
Video conferencing is a demanding application that requires consistently low latency while maintaining stable throughput over shallow buffers. While QUIC and MoQ's publish/subscribe model is well-suited for general media distribution, fulfilling the strict low-latency requirements of video conferencing demands distinct mechanisms optimized for this workload. Specifically, MoQ's rate control mechanisms, header structures, and overall operational models diverge fundamentally from state-of-the-art video conferencing architectures like WebRTC, which traditionally couple the Real-time Transport Protocol (RTP) with tightly integrated, purpose-built congestion control algorithms (CCAs) such as Google Congestion Control (GCC)~\cite{ietf-rmcat-gcc-02}.

We begin by exploring the interaction between the transport layer's congestion control and the application layer's rate adaptation in a MoQ video-conferencing prototype.


First, we observe that QUIC's default strict reliable transport (i.e., STREAM mode) has an adverse effect on real-time interactive media delivery. In fact, the reliable transport mechanism ``robs'' the application of the opportunity to employ a more intelligent, media-aware recovery mechanism than the blind retransmission of all lost data. We show that even a simple selective retransmission mechanism, implemented in the application layer over QUIC's unreliable DATAGRAM mode, significantly improves delivery efficiency (\S\ref{sec:reliability}).

Second, we show that bandwidth estimation based on congestion window and round trip time from common QUIC CCAs (e.g., CUBIC, BBR, and COPA) is fundamentally unreliable for video conferencing workloads. Our experiment reveals that MoQ may become stuck at low quality or experience severe instability in bitrate and media delivery (\S\ref{sec:trap}).


Third, we demonstrate that utilizing a more conservative, smoothed signal---such as the actual delivery rate---paired with an application-layer probing mechanism allows MoQ to escape frequent application-limited regimes and achieve stable, high-performance media delivery (\S\ref{sec:beyond}).



Finally, we share lessons learned and broader insights (\S\ref{sec:discussion}). In particular, we show that (i) MoQ is not a drop-in replacement or a silver bullet, (ii) effective deployment requires carefully designed information sharing and control across the transport and media layers, and (iii) while MoQ offers significant promise, important protocol gaps remain.

\section{Background}

\boldpara{Media over QUIC.}
Media over QUIC (MoQ)~\cite{ietf-moq-transport-22} is a publish/subscribe based media transport that runs over plain QUIC~\cite{rfc9000} or in conjunction with WebTransport~\cite{ietf-webtrans-overview-13}. MoQ organizes media into tracks, groups, and objects, and can operate both point-to-point and through intermediate relays for scalable low-latency delivery. QUIC’s fast connection setup and support for connection migration make MoQ attractive for live streaming and real-time communication.


\boldpara{Real-Time Communication.}
Media transport on the Internet has been divided between on-demand streaming and low-latency (sometimes interactive) protocols, with protocols such as DASH~\cite{mpeg_dash} and HLS~\cite{rfc8216} supporting large-scale distribution by leveraging existing HTTP infrastructure and Content Delivery Networks (CDNs).
In contrast, real-time communication (RTC) applications, such as video conferencing, prioritize low latency and timely media delivery and commonly use custom stacks (e.g., Zoom~\cite{michel:passive-zoom}) or WebRTC (e.g., Google Meet, Microsoft Teams).
While video-on-demand applications can buffer seconds of media, RTC applications prioritize timely delivery over reliability because media arriving even a few hundred milliseconds late may be unusable.
Real-time media transport must therefore accommodate changing network conditions while minimizing latency, packet loss, and playback interruptions.


\section{Measurement Setup}

\begin{figure*}[t]
    \centering
    \includegraphics[width=0.9\linewidth]{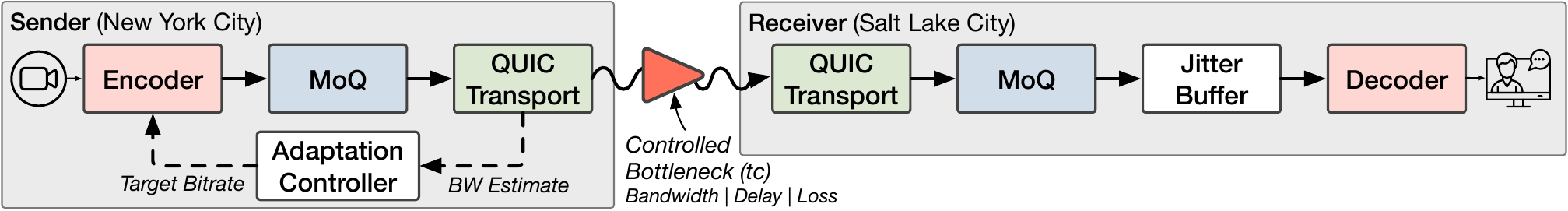}
    \caption{Experiment setup: a video-conferencing session between New York and Salt Lake City}
    \label{fig:system-architecture}
\end{figure*}

Our experiment setup on the FABRIC testbed~\cite{fabric-2019} is depicted in Figure~\ref{fig:system-architecture}. We send media from an endpoint in New York to a receiver in Salt Lake City via a controlled bottleneck. We send media bidirectionally, i.e., also from Salt Lake City to New York, but only discuss one direction here for simplicity.
The sender encodes video using GStreamer \cite{gstreamer} and transports it over MoQ and QUIC through the bottleneck to the receiver.
The adaptation controller receives bandwidth estimates from the transport and adjusts the bitrate and resolution for the encoder.
At the receiver side, a jitter buffer smooths media playback. 
Table~\ref{tab:parameters} summarizes the experiment parameters.

\begin{table}[h]
    \centering
    \small
    \caption{Experiment Parameters}
    \begin{tabular}{|c|c|}
        \hline
        \textbf{QUIC Library} & Quiche by Cloudflare~\cite{cloudflare_quiche_2018} \\
        \hline
        \textbf{MoQ Library} & MoQ-Dev~\cite{moq-dev_moq_2022} \\
        \hline
        \textbf{Video res., FPS} & 144p--720p, 30 FPS \\
        \hline
        \textbf{Video Codec} & H264, VP9 \\
        \hline
        \textbf{AQM} & FQ-CoDel \\
        \hline
        \textbf{FABRIC sites} & NY and Salt Lake City \\
        \hline
        \textbf{Base RTT} & \textasciitilde{} 53 ms \\
        \hline
    \end{tabular}

    \label{tab:parameters}
\end{table}

\section{Rethinking Reliability}
\label{sec:reliability}

\begin{figure*}[t]
    \centering
    \begin{minipage}[t]{0.626\textwidth}
        \centering
        \begin{subfigure}[b]{0.49\linewidth}
      \centering
      \includegraphics[width=\linewidth]{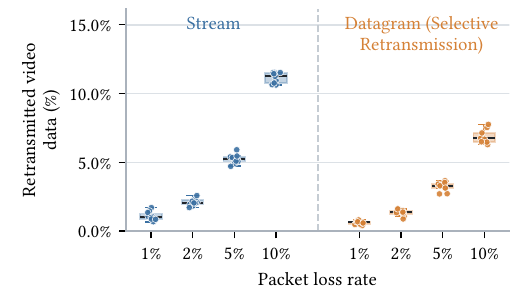}
      \caption{Retransmission Overhead}
      \label{fig:retrans-perc}
    \end{subfigure}
    \hfill
    \begin{subfigure}[b]{0.49\linewidth}
      \centering
      \includegraphics[width=\linewidth]{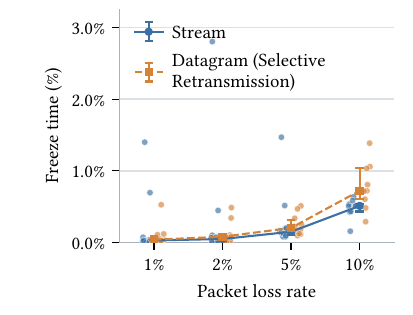}
      \caption{Freeze Time}
      \label{fig:freeze-time}
    \end{subfigure}
    \caption{Selective retransmissions in datagram mode deliver comparable performance at fewer retransmissions.}
    \label{fig:retrans-overhead}
    \end{minipage}
    \hspace{0.03\textwidth}
    \begin{minipage}[t]{0.335\textwidth}
        \centering
        \includegraphics[width=\linewidth]{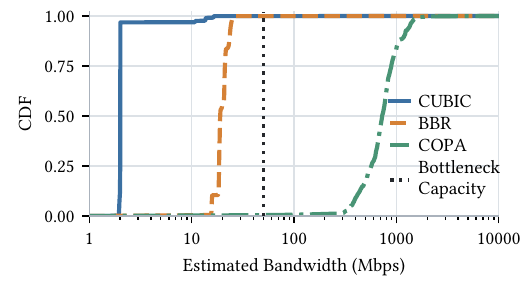}
        \caption{Bandwidth estimate using different CCAs without congestion}
        \label{fig:uncongested-bw-estimate}
    \end{minipage}
\end{figure*}

By default, QUIC provides strict reliable delivery~\cite{rfc9000}, retransmitting every lost data regardless of its importance. While beneficial for traditional web traffic, this strict reliability ``steals'' the application's ability to prioritize which data or packets actually warrant recovery. 
For instance, in a Scalable Video Codec (SVC), the loss of a base-layer frame halts the decoder, thus would need recovery, whereas a lost enhancement-layer frame merely causes a transient quality drop. Furthermore, recovering a lost frame is useless if it arrives past its real-time playback deadline. 

\boldpara{Selective retransmission over datagrams:} 
To strike the right balance, we bypass QUIC's fully reliable streams in favor of its Unreliable Datagram Extension (RFC 9221~\cite{rfc9221}). Unlike raw UDP, QUIC datagrams skip retransmissions but still feed loss signals into the underlying CCA. We couple this with an application-layer \textit{selective retransmission} mechanism in MoQ, pushing reliability logic up to the media layer.
First, we retransmit only critical base-layer frames, allowing enhancement frames to be delivered unreliably. 
Second, we limit retransmissions based on a deadline and track whether frames arrive within 400~ms, recommended by ITU-T~\cite{ITUTG1010}. 

\boldpara{Result:}
In our experiment, we introduce random packet loss on the link with increasing probability.
Figure~\ref{fig:retrans-overhead} shows the aggregated results over 10 runs. Figure~\ref{fig:retrans-perc} shows that our selective retransmission mechanism reduces the overall overhead, reducing the median retransmitted video bytes by 38.1\% with 5\% packet loss (5.06\%$\rightarrow$3.13\%) and 39.7\% with 10\% packet loss (10.76\%$\rightarrow$6.49\%) while introducing negligible increase in freeze time, even with 10\% packet loss (Figure~\ref{fig:freeze-time}).

\section{The Rate Estimation Trap}
\label{sec:trap}



Video conferencing applications continuously adapt video quality to match available network capacity. To do so, the application determines a target bitrate and passes it to the video encoder, which then selects an appropriate resolution, frame rate, and compression level. We posit a research question:
\textit{Given the separation between the MoQ application layer and the QUIC transport layer, what is the optimal mechanism for target bitrate adaptation in video conferencing?}

In Media over QUIC (MoQ), available bandwidth is commonly estimated from the state maintained by the underlying QUIC congestion control algorithm. A widely used approximation computes the achievable sending rate as the QUIC congestion window divided by round-trip time ($\frac{CWND}{RTT}$). 
Intuitively, \textit{CWND} limits the amount of in-flight data, while \textit{RTT} determines how quickly new data are allowed to be transmitted. Their ratio therefore provides an estimate of the sustainable sending rate. 

In this section, we evaluate this bandwidth estimation approach across three QUIC congestion control algorithms---CUBIC \cite{rfc9438}, BBRv2 \cite{cardwell-iccrg-bbr-congestion-control-02}, and COPA \cite{copa}---and assess whether it provides sufficiently accurate and stable target bitrate estimates for interactive video conferencing workload.


\subsection{Adaptation without Congestion}
\label{sec:adaptwithout}


\boldpara{Experiment Setup.}
Our experiment setup is as Table~\ref{tab:parameters}. We set the bottleneck link capacity to 50 Mbps, allowing MoQ to send video at the highest quality at 5 Mbps without saturating the link. For this experiment, we do not introduce any congestion. We repeat each run 10 times for each CCA. 

\boldpara{Finding \#1: CUBIC gets stuck in the application-limited regime.}
Figure~\ref{fig:uncongested-bw-estimate} shows that CUBIC consistently \textit{underestimates} the available bandwidth, causing the application to select a lower target bitrate and consequently transmit lower-quality video. 
In fact, under CUBIC the receiver receives low-quality 360p video for 96.8\% of the time.

This behavior stems from CUBIC's handling of application-limited traffic. When the sender application has insufficient data to fully utilize the current congestion window, outgoing packets are marked as \textit{application-limited}. Acknowledgments for such packets do not contribute to congestion window growth. 
As a result, the congestion window remains small even when substantial unused bandwidth is available and produces a low bandwidth estimate. This limits the encoder's target bitrate, and the application sends lower quality video with less data. This results in the flow remaining application-limited and preventing the congestion window from growing, 
thus creating a negative feedback loop for CUBIC that traps the application at a low bitrate despite abundant available network capacity. 

\boldpara{Finding \#2: BBR is able to exit the application-limited regime via aggressive startup and probing.}
For BBR, the bandwidth estimate reaches closer to the actual bottleneck capacity as shown in Figure~\ref{fig:uncongested-bw-estimate} and the video quality successfully adapts to the highest quality.
BBR allows the receiver to get the highest 720p video for 99.8\% of the time.

Further analysis of BBR shows that it is able to escape the application-limited phase because BBR increases its congestion window up to two times its initial congestion window \textit{even when the acknowledgments are from application-limited samples}.
As the congestion window grows, the bandwidth estimate also increases, which in turn raises the application's target bitrate. The higher target bitrate causes the application to transmit more data, eventually allowing the flow to utilize a larger fraction of the available network capacity.  

\boldpara{Finding \#3: COPA overestimates the capacity by heavily relying on delay signal.}
COPA, on the other hand, shows severe overestimation of the bottleneck bandwidth.
In Figure~\ref{fig:uncongested-bw-estimate}, COPA's median bandwidth estimate reaches around 700~Mbps while the actual bandwidth is 50~Mbps. 
COPA allows the receiver to get the highest 720p video for 99.9\% of the time. However, this is merely because the bottleneck bandwidth estimation is always higher than the required video bitrate for sending 720p video.

As a delay-based congestion control algorithm, COPA increases its congestion window aggressively when it observes little or no queuing delay. In our uncongested setting, where the application transmits substantially less traffic than the bottleneck capacity, queuing delay remains near zero. As a result, COPA excessively increases its congestion window, leading to substantial overestimation of available bandwidth. 


\subsection{Adaptation with Congestion}
\label{sec:moq-with-congestion}

\begin{figure*}[t]
    \centering
    \begin{subfigure}[b]{0.33\textwidth}
        \centering
        \includegraphics[width=\linewidth]{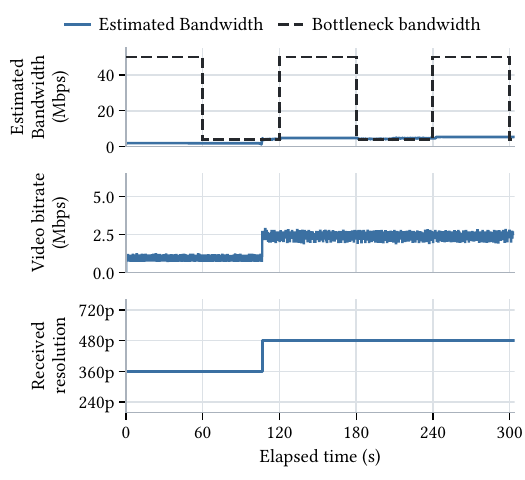}
        \caption{CUBIC Adaptation Behavior}
        \label{fig:cubic-bwe}
    \end{subfigure}
    \hfill
    \begin{subfigure}[b]{0.33\textwidth}
        \centering
        \includegraphics[width=\linewidth]{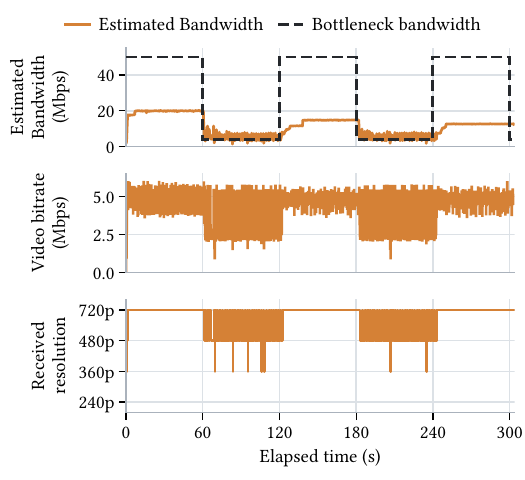}
        \caption{BBR Adaptation Behavior}
        \label{fig:bbr-bwe}
    \end{subfigure}
    \hfill
    \begin{subfigure}[b]{0.33\textwidth}
        \centering
        \includegraphics[width=\linewidth]{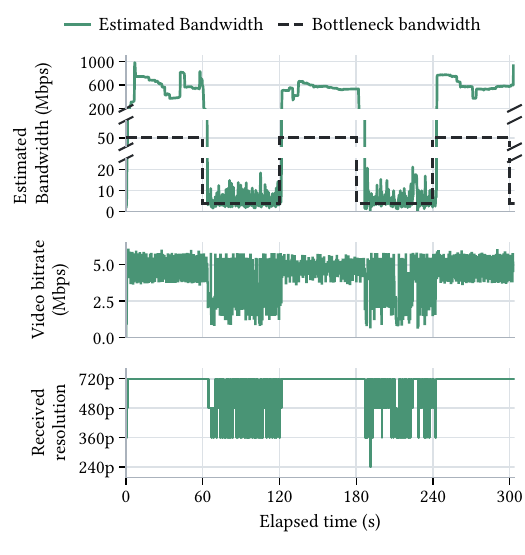}
        \caption{COPA Adaptation Behavior}
        \label{fig:copa-bwe}
    \end{subfigure}

     \vspace{0.3cm}

    \caption{Bandwidth Estimation, video bitrate, and received video resolution during a 5-minute video call.}
    \label{fig:congested-cca}
\end{figure*}

\boldpara{Experiment Setup:}
We conduct a five-minute experiment with a baseline bottleneck capacity of 50 Mbps, and constrain the link to 4 Mbps during 60-120 s and 180-240 s. We repeat each experiment 10 times for each CCA.

\begin{figure}[t]
    \centering
    \includegraphics[width=0.9\linewidth]{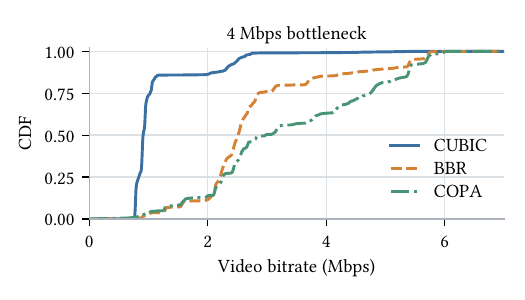}
    \caption{Video bitrate achieved during congestion.}
    \label{fig:vide-br-cdf}
\end{figure}

\boldpara{Finding \#4. Bandwidth estimation based on $\frac{CWND}{RTT}$ is fundamentally unreliable for interactive video conferencing workloads.}
Across all evaluated congestion control algorithms, we observe either persistent estimation bias or severe temporal instability.
With CUBIC, the estimator becomes trapped in an application-limited state (Figure~\ref{fig:cubic-bwe}),
confirming its issue noted in Section~\ref{sec:adaptwithout}.
Figure~\ref{fig:bbr-bwe} shows that BBR avoids this underutilization problem but produces highly variable bandwidth estimates during 
congestion, resulting in unstable bitrate adaptation.
Figure~\ref{fig:copa-bwe} demonstrates that COPA consistently overestimates available bandwidth and likewise generates unstable bitrate decisions. This instability results in fluctuating video resolution values during congestion. Figure \ref{fig:vide-br-cdf} shows that video bitrates exceed the bottleneck capacity for a substantial fraction of time with BBR and COPA.

\textit{Analysis:}
During congestion, both BBR and COPA exhibit substantial fluctuations in their bandwidth estimates. These fluctuations propagate directly to the application's target bitrate selection, causing frequent changes in the transmitted video bitrate. The resulting variation in traffic generation further perturbs the congestion-control dynamics, creating a vicious feedback loop between transport-layer bandwidth estimation and application-layer bitrate adaptation. 

\subsection{Lessons Learned and Takeaways}

\boldpara{Need for generic, stable, and CCA-agnostic signal for bitrate adaptation.}
Our results show that the same bandwidth estimation formula, $\frac{CWND}{RTT}$, produces drastically different outcomes depending on the underlying congestion control algorithm. CUBIC systematically underestimates available bandwidth, COPA significantly overestimates it, and BBR exhibits substantial temporal variability under congestion. These observations indicate that congestion window size is not a reliable and generic proxy for real-time media. 
Instead, bitrate adaptation should rely on a signal that more directly reflects sustainable sending rates while remaining largely independent of congestion-control-specific behavior.

\boldpara{Need for a probing mechanism to escape the application-limited regime.}
Unlike large data transfer traffic or recorded video streaming applications, interactive video conferencing applications frequently operate in an application-limited state, particularly when network capacity exceeds the bitrate required by the selected video quality at the moment. In such scenarios, transport-layer feedback is insufficient to reveal the available capacity, causing the application to become trapped at an unnecessarily low bitrate. Our CUBIC experiments demonstrate that once this feedback loop forms, the sender may remain stuck despite substantial unused bandwidth. 
These results suggest that adaptation mechanisms should periodically test for additional available capacity rather than relying solely on passive transport feedback.

\section{From Diagnosis to Mitigation}
\label{sec:beyond}

\begin{figure*}[t]
    \centering
    \begin{subfigure}[b]{0.33\textwidth}
        \centering
        \includegraphics[width=\linewidth]{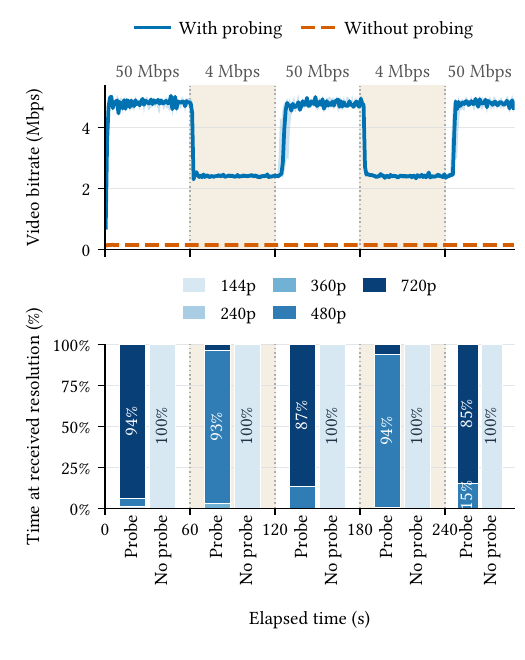}
        \caption{Effect of Probing with CUBIC}
        \label{fig:probe-comp-cubic}
    \end{subfigure}
    \hfill
    \begin{subfigure}[b]{0.33\textwidth}
        \centering
        \includegraphics[width=\linewidth]{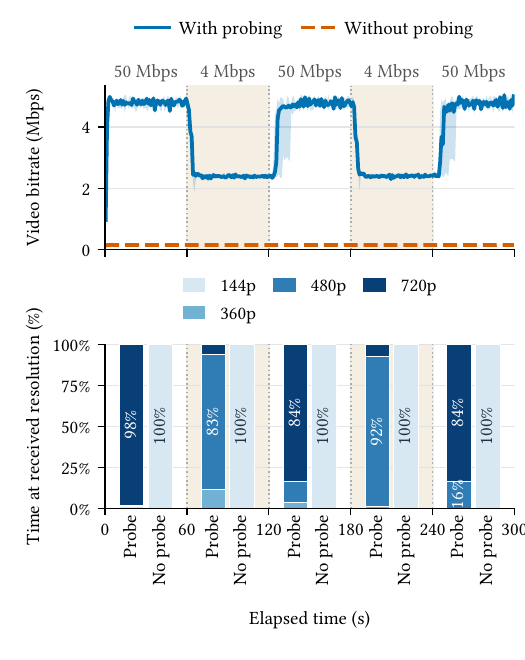}
        \caption{Effect of Probing with BBR}
        \label{fig:probe-comp-bbr}
    \end{subfigure}
    \hfill
    \begin{subfigure}[b]{0.33\textwidth}
        \centering
        \includegraphics[width=\linewidth]{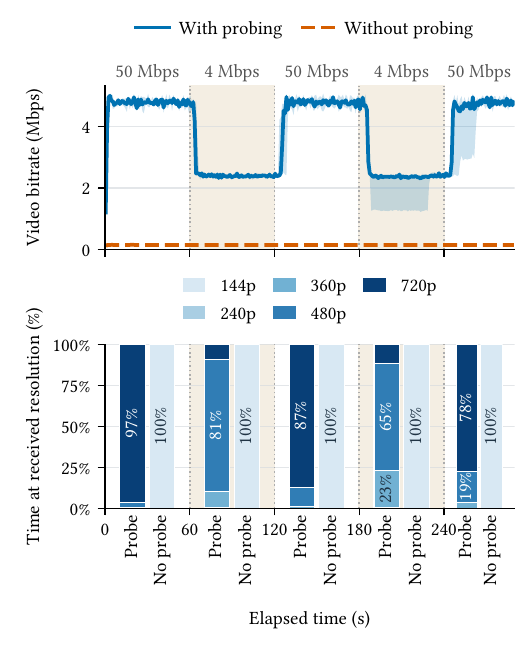}
        \caption{Effect of Probing with COPA}
        \label{fig:probe-comp-copa}
    \end{subfigure}
    \caption{Probing can effectively help achieve appropriate video resolution while keeping the quality stable during congestion.}
    \label{fig:probe-comp}
\end{figure*}

The previous section identified two fundamental limitations of congestion-window-based adaptation: (i) the lack of a generic and stable bandwidth signal across CCAs, and (ii) the inability to discover additional capacity while operating in an application-limited regime. In this section, we examine two corresponding mechanisms designed to address these shortcomings. We replace congestion-window-based estimation with delivery-rate-based adaptation and introduce a lightweight probing mechanism to periodically test for available capacity.


\begin{enumerate}[leftmargin=2em, itemsep=0pt, topsep=0.25em]
    \item \textbf{Delivery rate-based adaptation:}
An effective adaptation signal should directly reflect the achievable media sending rate,
remain largely independent of congestion-control-specific behavior, and be easily obtainable from the QUIC transport layer.
To this end, we employ \textit{delivery rate} as a signal to guide video bitrate adaptation. For each delivery sample, the sender computes $delivery\_rate=min(send\_rate,ack\_rate)$. Bounding the sample by the sending rate limits overestimation when acknowledgments arrive in bursts. 
In fact, BBR uses a maximum filter over delivery-rate samples to estimate bottleneck bandwidth (BtlBW), which makes delivery rate a promising signal.

    \item \textbf{Probing traffic on a separate QUIC stream:}
To escape the application-limited regime, we implement a lightweight probing mechanism, which operates on a separate stream than media traffic, leveraging QUIC's multi-stream feature. Our mechanism briefly increases the total load periodically with dummy data, then measures the resulting delivery rate to assess whether the path can sustain a higher video bitrate. We sustain each probe burst for at least one evaluation interval to capture its effect on the measured delivery rate. In steady state, successive probe bursts are separated by at least two seconds.

\end{enumerate}

\boldpara{Result:}
We run the same experiment as in Section~\ref{sec:moq-with-congestion} and aggregate the results over 10 runs.
Figure \ref{fig:probe-comp} shows the median bitrate achieved for CUBIC, BBR and COPA with shaded regions covering the quartile ranges. 

First, Figures~\ref{fig:probe-comp-cubic}--\ref{fig:probe-comp-copa} show that the bitrate follows the congestion and properly increases after congestion is lifted, demonstrating the necessity and effectiveness of a probing mechanism. 
Without probing, all three CCAs remain at very low bitrates even when sufficient bandwidth is available. 
With probing, the video bitrate increases to utilize available bandwidth and decreases during congestion, resulting in higher percentage of time in better video quality. 

Second, the delivery-rate-based adaptation mechanism exhibits a much more stable video bitrate progression with and without congestion when compared to congestion window-based adaptation. 
During congestion, the measured delivery rate decreases to reflect the reduced available bandwidth. 
After congestion is removed, probing makes the transport send more data and the feedback updates the delivery rate estimate to a higher value.

\section{Discussion}
\label{sec:discussion}

Our findings reveal several broader implications for the design of MoQ-based interactive media systems going forward.

\boldpara{MoQ is not a Silver Bullet.}
Despite the hype, our study suggests that MoQ is not a \textit{silver bullet} for all media applications.
Different workloads impose different requirements and video conferencing requires consistently low end-to-end latency while maintaining adequate throughput.
Meeting these goals requires substantially more than transporting media over QUIC.
We argue this is not merely an engineering issue; we must identify the right abstractions and interfaces to make MoQ useful.
A performant video-conferencing system requires tight coordination among rate control, probing, feedback loops, encoder control, loss recovery, and timing-aware delivery.
Without careful design, developers may end up reimplementing key components of mature RTC stacks in MoQ's application layer, reinventing the wheel atop QUIC.

\boldpara{Information Sharing and Control across Layers.}
A key lesson from our study is that supporting MoQ's diverse use cases~\cite{curley:moq-use-cases, english:refactoring-internet-real-time-media-stack} requires better coordination between the media and transport layers.
First, RTC applications rely on application-level framing~\cite{clark1990architectural}, which lets them weigh each frame's importance and playback deadline when deciding what to send or recover.
While MoQ preserves frame boundaries as objects and lets applications prioritize or abandon them, retransmission and packetization remain within the QUIC library.
Second, tailoring congestion control to these priorities requires transport feedback and application influence over transmission.
Strict layer separation can thus limit optimizations for real-time video.
WebRTC has been criticized as monolithic~\cite{michel:scallop}, but its tight integration enables rich information exchange among congestion control, bandwidth estimation, pacing, and encoding, contributing significantly to its success.
We therefore argue that MoQ's long-term success will depend on richer, standardized interfaces between media applications and QUIC implementations.

%
%

\boldpara{Promises and Gaps.}
At the same time, MoQ provides many promising building blocks.
By leveraging QUIC, MoQ inherits a modern transport substrate with stream multiplexing, connection migration for mobility, and room for application-specific innovation.
Furthermore, the publisher-relay-subscriber architecture aligns with media applications, from video-on-demand and live streaming to real-time conferencing.
For example, MoQ relays could serve a role similar to today's selective forwarding units (SFUs).
Moreover, MoQ's support for streams and tracks creates opportunities to transport layered encodings efficiently, such as base and enhancement layers, while avoiding head-of-line blocking across independent streams.
Nonetheless, many mechanisms essential for interactive media delivery remain unspecified or insufficiently explored, leaving a considerable gap between the protocol's potential and its readiness for applications.
Realizing this potential depends on using these building blocks effectively.

\section{Related Work}

\boldpara{Congestion Control for Real-time Media.}
RTC congestion controllers provide target bitrate estimates for video encoders.
In WebRTC, GCC~\cite{ietf-rmcat-gcc-02} is a rate-based algorithm that combines the one-way delay gradient with loss signals.
SCReAM ~\cite{rfc8298} is window-based and applies TCP's self-clocking principle. NADA~\cite{rfc8698} is a rate-based algorithm that unifies queuing delay, packet loss, and ECN markings into a single aggregate congestion signal.
Prior work shows the value of integrating video encoding with the transport.
Salsify~\cite{fouladi2018salsify} merges codec and congestion control into one loop using a custom codec.
Engelbart and Ott~\cite{engelbart2021congestion} study application- and transport-level congestion control for RTP over QUIC (RoQ).
Within MoQ, Gurel et al.~\cite{gurel2023media} find that client-side bandwidth measurements can be more accurate than transport-derived server-side estimates, while Shirani~\cite{shirani2026cross} proposes cross-layer prediction and relay-side adaptation for application-limited streams.
Unlike these, we study how bandwidth estimates from general-purpose CCAs affect bitrate adaptation in MoQ conferencing.
Vidaptive~\cite{karimi2026tight} fills idle periods with dummy packets to keep a delay-based CCA backlogged.
We instead evaluate unmodified QUIC CCAs and application-layer probing to address estimation errors.




\boldpara{Media Streaming and Conferencing over QUIC.}
Prior work has explored QUIC for video conferencing, remote rendering, and adaptive streaming. Gurel et al.~\cite{gurel2026time} demonstrate a MoQ conferencing system that enables time-shifted playback through relay-side caching.
However, the system lacks automatic bitrate adaptation, whereas we evaluate bandwidth estimation and bitrate adaptation across several congestion control algorithms.
Mejías et al.~\cite{mejias2025streaming} compare MoQ, RoQ, and WebRTC for remotely rendered XR scenes. Other studies evaluate MoQ against low-latency DASH~\cite{gurel2024media,nguyen2025streaming} and investigate QUIC's performance for adaptive streaming~\cite{sidhu2026video}.
Ravuri et al.~\cite{ravuri2023adaptive} and Demir et al.~\cite{demir2026multiplexing} each propose a partially reliable approach to media delivery over QUIC.
These approaches show the benefits of differentiated reliability. In contrast, we investigate application-layer selective retransmission over QUIC datagrams for video conferencing, and focus on transport efficiency.


\section{Conclusion}
We investigate video conferencing over MoQ and show that transport-layer dynamics can manifest as application-layer instability, degrading media quality despite sufficient bandwidth. Our findings highlight the need for richer media adaptation mechanisms and closer interaction between the media and transport layers for real-time communication.


\bibliographystyle{ACM-Reference-Format}
\bibliography{references}

\newpage

\appendix

\section{Ethics}
This work does not raise any ethical issues. All measurements are based on active experiments conducted on the FABRIC testbed, with all test traffic generated by the authors.

\end{document}